\documentclass[%
preprint,
 amsmath,amssymb,
 aps,
 pre,
]{revtex4-2}

\usepackage{hyperref} 
\usepackage{graphicx}
\usepackage{dcolumn}
\usepackage{bm}

\usepackage[final,markup=bfit,deletedmarkup=xout,commentmarkup=uwave]{changes}

\definechangesauthor[name={Fran\c{c}ois G Schmitt},color=purple]{FS}
\definechangesauthor[name={YX Huang}, color=orange]{YH}
\newtheorem{proposition}{Proposition}
\newtheorem{corollary}{Corollary}

\newenvironment{proof}
{\par\noindent\textit{Proof.}\ }
{\hfill$\square$\par}

\begin{document}

\preprint{APS/123-QED}

\title{Multifractal Volterra processes: theory and application to turbulence}

\author{Fran\c{c}ois G. Schmitt}
 \email{francois.schmitt@cnrs.fr}
\affiliation{%
 Laboratory of Oceanology and Geosciences, UMR LOG 8187\\
 CNRS, Univ. Lille, ULCO, Wimereux, France 
}%


\author{Yongxiang Huang}
 \email{yongxianghuang@gmail.com}
\affiliation{
 Center for Marine Meteorology and Climate Change \& College of Ocean and Earth Sciences,
 Xiamen University, Xiamen, China \\ State Key Laboratory of Ocean Engineering, Shanghai Jiao Tong University, 
    Shanghai, China
}%


\date{\today}

\begin{abstract}
For many applications in the atmospheric or oceanic environments, or in engineering, the generation of stochastic simulations possessing multifractal scaling properties is needed. We propose here a new stochastic algorithm to generate an intermittent time series possessing the relevant multifractal properties: the multifractal Volterra process. This is written through a stochastic integral $V (t)=\int_0^t K_h(t,s) (\epsilon(s))^{1/p}dW(s)$  where $h \in (0,1)$ is a parameter ($h=1/3$ for the Eulerian turbulent velocity field), $\epsilon(t)$ is a process obtained through a multiplicative cascade that mimics the energy flux, $p>0$, $W(t)$ is a Wiener process and the kernel $K_h (t,s)$ is chosen \replaced[id=YH]{so as}{so that} to obtain the relevant scaling properties. We demonstrate that this process has multiscaling properties of the form \replaced[id=YH]{$\mathbb{E}[ \vert \Delta_{\ell} V\vert^q ]  \sim \ell^{\zeta(q)}$}{$ \mathbb{E}[ \vert \Delta_{\ell} V_h\vert^q ]  \sim \ell^{\zeta(q)}$} where $\zeta(q)=qh-K(q/p)$ is 
the nonlinear moment function and $K(q)$ is the departure from \replaced[id=YH]{linearity}{linerarity}, with $K(1)=0$. \replaced[id=YH]{As an illustration, we show}{We show as illustration} 
some simulations mimicking velocity turbulence.
This approach can have applications for non-stationary simulations of multifractal fields in atmospheric and oceanic turbulence, in fluid engineering and also in finance.
\end{abstract}

\maketitle


\section{\label{sec:intro}Introduction}

Fully developed turbulence is often considered as a prototype of \replaced[id=YH]{a complex}{complex} system, with a large range of scales involved and huge fluctuations called intermittency. 
In such \replaced[id=YH]{a system}{system} there is the so-called Richardson-Kolmogorov cascade, where the energy is injected at large scales, and is transferred from large to small scales in the inertial range, until the dissipation scales where energy dissipates into heat \cite{Frisch1995}.  
In the inertial range, the velocity field possesses scaling and intermittent properties with multifractal characteristics: the \replaced[id=YH]{velocity increments}{increments,
also called structure functions,} are written as $\Delta_{\ell} V = V(t+\ell)-V(t)$, where $V$ is one component of the velocity vector, $t$ is the time (we consider here scaling in time) and $\ell$ is an increment in the inertial range. In this framework the scaling and multifractal properties of the increments are characterized through their statistical moments of order $q>0$\added[id=YH]{, called structure functions}. \replaced[id=YH]{They are written as}{They write} \cite{Frisch1995,Schmitt2016}:
\begin{equation}
\mathbb{E}[ \vert \Delta_{\ell} V\vert^q ] =C_q \ell^{\zeta(q)}
\label{eq1}
\end{equation}
where $\mathbb{E}[ \cdot ]$ denotes expectation, $C_q$ is a constant, and $\zeta(q)$ is a concave moment function which characterizes the non-stationary multifractal process. Since \citet{Novikov1990}, it is known
that continuous scale invariance involves log-infinitely divisible (log-ID)
stochastic models. In such \replaced[id=YH]{a framework}{framework}, the analytical expression of the moment function depends on the ID distribution considered. For example, for the classical lognormal multifractal velocity field it is a quadratic function \cite{Kolmogorov1962}, for the log-Poisson model
the nonlinear term is exponential \cite{She1994,Dubrulle1994},
and for the log-stable model, it is a power-law with an exponent between
0 and 2 \cite{Schertzer1987,Kida1991,Schmitt1992}. This multiscaling is a very general property of turbulent time series, found for the velocity field as well as for passive scalars such as the temperature field. It is also found in many different complex fields possessing \replaced[id=YH]{a large number}{large number} of interacting elements, such as finance, fracture processes, astrophysics, atmospheric and oceanic fields, or climate. 

Here our objective is to generate a 1D stochastic process able to reproduce such intermittent and scaling properties, being non-stationary with stationary increments, involving a log-ID underlying multiplicative cascade model. In other words, we would like to verify \replaced[id=YH]{Eq.}{equation}~\eqref{eq1}, with $\zeta(q) = q \zeta(1)-K(q) $, where $H=\zeta(1)$ is the Hurst index which characterizes the non-stationarity of
the mean ($0<H<1$), and $K(q)$ is a convex non-linear term whose analytical expression depends on the log-ID model chosen, and which verifies $K(1)=0$.
More generally, inspired by a classical relation in turbulence, we will seek to have:
\begin{equation}
\zeta(q)=qh-K(q/p)
\label{eq2}
\end{equation}
where $h \in (0,1)$ is a parameter, $p>0$ and the normalisation $K(1)=0$ giving here $\zeta(p)=ph$. We shall note 
 that the Hurst index $H$ here is in general different from the internal parameter $h$,  
since we have $H=\zeta(1)=h-K(1/p)$. Since $K(q)$ is negative in the interval $q \in (0,1)$, $H>h$ for $p>1$.

The next section presents a \replaced[id=YH]{moving-average representation of fractional Brownian motion, which forms the basis of our proposal; it also presents}{moving average expression for the fractional
Brownian motion, which we use as a model for our proposal; it presents also}
the framework of cone-like construction of continuous multiplicative cascades, and then the model we are proposing here. Section \ref{sec:comparison} presents comparisons with existing models. Section \ref{sec:illustration} presents a numerical implementation with \replaced[id=YH]{an example}{two examples}.\comment[id=YH]{The second example (climate) is currently commented out.} Discussion, perspectives and conclusions form the last section.

\section{\label{sec:theory}Theoretical expressions}

In this section we present theoretical expressions, first for the construction
of a fractional Brownian motion, then for continuous multiplicative processes 
involving log-ID random variables, and finally for our proposal, the multifractal Volterra process.

\subsection{\label{sec:fBm}An expression for the fractional Brownian motion}

\begin{figure}[htbp]
\centerline{\includegraphics[width=0.85\linewidth,clip]{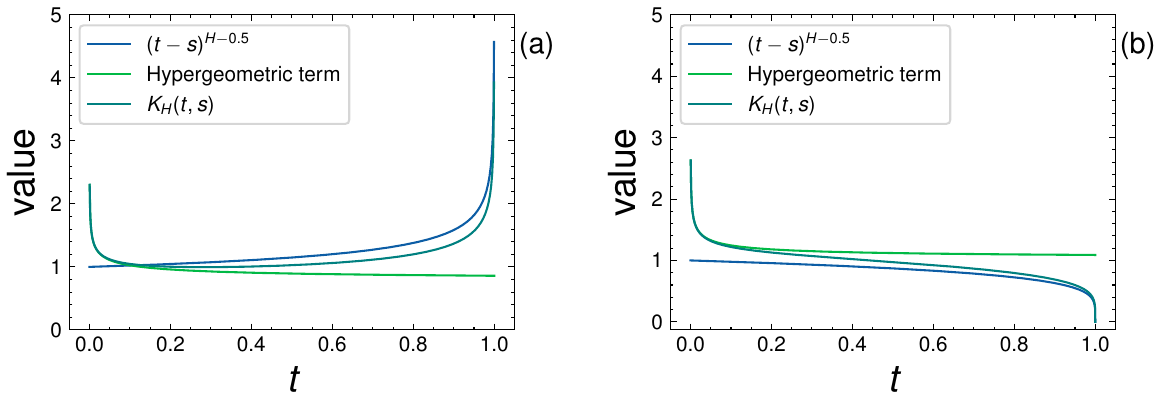}}
\caption{Illustration of the terms composing the kernel used for the fBm generation, for $H=0.3$ (left) and $H=0.7$ (right). }
\label{fig:kernel}
\end{figure}

Brownian motion, or Wiener process, is known to be self-similar, or \replaced[id=YH]{a scaling}{scaling} process with moment function $\zeta_W(q)=q/2$. Since the early works of Kolmogorov \cite{Kolmogorov1940} and 
Mandelbrot \cite{Mandelbrot1968}, fractional generalizations have been considered, called fractional Brownian motion (fBm), \replaced[id=YH]{which is}{being} a Gaussian process $B_H(t)$ with covariance $\operatorname{Cov}\!\left(B_H(t),B_H(s)\right)=\frac{1}{2}\left(t^{2H}+s^{2H}-|t-s|^{2H}\right)$ with parameter $H \in (0,1)$.  \replaced[id=YH]{An}{A} fBm has stationary increments and the moment function $\zeta_{B_H}(q)=qH$, showing that the parameter $H$ is also the Hurst number of the process. 
One useful expression generating a fBm process is the one proposed by \citet{Decreusefond1999}, involving a Volterra-type integral representation
with a deterministic kernel:
\begin{equation}
B_H(t)=\int_0^t K_H(t,s) d W(s)
\label{eq3}
\end{equation}
where the kernel is given by:
\begin{equation}
K_H(t,s)=\frac{f(t/s)}{\gamma}(t-s)^{H-1/2}
\label{eq4}
\end{equation}
with the constant $\gamma=\Gamma(H+1/2)$ ($\Gamma$ is the \replaced[id=YH]{$\Gamma$-function}{$Gamma$-function}) and $f$ is given using a Gauss hypergeometric function \cite{Nikiforov1988}: $f(u)=F(H-1/2,1/2-H,H+1/2,1-u)$. This term arises as a closed-form evaluation 
of an integral and ensures the correct covariance structure. The different terms composing the kernel
are represented in Figure \ref{fig:kernel} for $H=0.3$ and $H=0.7$.

It can be seen that the kernel has scaling properties: for $a>0$ we have
$K_H({a}t,{a}s)=\frac{f(t/s)}{\gamma}({a}t-{a}s)^{H-1/2}={a^{H-1/2}}K_H(t,s)$.
From this, and using the scaling property of the Wiener process, it can be directly shown that the proposed process has the expected scaling property: 
\begin{align}
\begin{split}
B_H({a}t) 
& = \int_0^{at} K_H(at,s) d W(s) = \int_0^{t} K_H(at,as') d W(as') \\ 
&  \overset{d}{=} {a^{H-1/2}}{a^{1/2}}\int_0^{t} K_H(t,s') d W(s') \overset{d}{=} {a^{H}}B_H(t)
\label{eq:scaling}
\end{split}
\end{align}
where ``$\overset{d}{=}$'' means equality in distribution. Hence the scaling property of $B_H(t)$, with $\zeta_{B_H}(q)=qH$. Let us remark here that
$\Delta_{\ell}B_H=B_H(t+\ell)-B_H(t) \overset{d}{=} B_H(\ell)-B_H(0)$ since the increments are stationary. Since $B_H(0)=0$ this shows that 
$\mathbb{E}[ \vert \Delta_{\ell} B_H\vert^q ]=\mathbb{E}[ \vert B_H(\ell)\vert^q ]$. The same approach will apply in the sections below.

\subsection{\label{sec:generation}Generation of continuous multiplicative cascades}
In 1962, Kolmogorov \cite{Kolmogorov1962} proposed a multifractal description of the velocity field, although no explicit generation mechanism was provided. The first model capable of producing a multifractal process in turbulence was the multiplicative cascade introduced by Yaglom in 1966 \cite{Yaglom1966}. The term multifractal was introduced much later by \citet{Parisi1985}, who formalized the link between nonlinear scaling exponents and a spectrum of singularities. Yaglom’s model is discrete in scale and was initially formulated for a log-normal cascade.
A continuous-scale formulation involving log-ID random variables was first proposed by \citet{Schmitt2001}, who constructed a cascade model defined at all scales and based on stochastic integration over conical domains. Following this, more precise log–ID continuous multiplicative cascade models were proposed in the early 2000s, providing a scale-continuous and infinitely divisible description of intermittency \cite{Muzy2002,Bacry2003}.
We are using here an algorithm based on these references. 

\begin{figure}[htbp]
\centerline{\includegraphics[width=0.86\linewidth,clip]{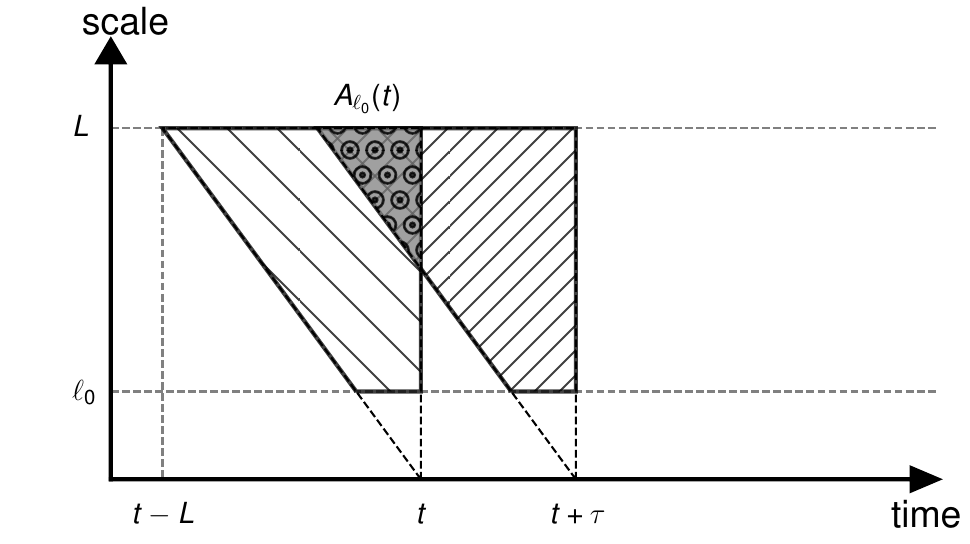}}
\caption{Illustration of the continuous multiplicative cascade: the cone $A_{\ell_0}(t)$. This also illustrates the correlation structure of the multiplicative cascade: two successive cones based on time $t$ and time $t+\tau$, showing how such construction generates a long-range correlated process, since the area of the intersection of the cones indicates the correlation, which is 
proportional to \replaced[id=YH]{$\ln(L/\tau)$}{$\ln L/\tau$}.  }
\label{fig:cone}
\end{figure}

First we introduce an ID random measure $M$ associated with a control measure $m$: it is an additive independently scattered random measure
such that, for a set $A$, $M(A)$ is \replaced[id=YH]{an}{a} ID random variable whose second Laplace characteristic function $\Psi(q)$ is written as \cite{Applebaum2009,Taqqu1994}:
\begin{equation}
    \mathbb{E}[  e^{qM(A)} ] =e^{\Psi(q) m(A)}
\end{equation}
where   $\Psi(q)$ has an
analytical expression depending on the ID model (e.g. $\frac{1}{2}\sigma^2 q^2$ for a Gaussian process, where $\sigma^2$ is the variance). Such \replaced[id=YH]{a random}{random} measure is additive for disjoint sets: for sets $A$ and $B$ with $A \cap B =\emptyset$, we have for the control measure $m(A \cup B)= m(A)+m(B)$ and for random variables $M(A \cup B) = M(A)+M(B)$. Continuous multifractal cascades are modeled as the
exponential of an ID random measure on a cone, where
the control measure is a positive measure on the time-scale half-plane $ \{ (t,l);\, l>0\}$: \replaced[id=YH]{$m(dt,d\ell)=\frac{dt\,d\ell}{\ell^2}$}{$ m(dt,dl)=\frac{dt dl }{l^2}$}.  The cone over which the integration is done is the following (see Fig.~\ref{fig:cone}): $A_{\ell_0}(t)   = \{(t',\ell') : \ell_0\le \ell'\le L; \,\,\, \,\, t-\ell' \le t' \le t\}$ where $t$ is time and $\ell_0$ is the resolution. This is causal since it involves only values of $t' \le t$. 
Here, we consider large scale ratios $\lambda = L/\ell_0$.

The cone construction is done here to generate an intermittent process with long-range power-law correlations. First, we note that the control measure of the cone $A_{\ell_0}$ has a logarithmic divergence: 
\begin{equation}
    m(A_{\ell_0}(t))=\int_{\ell_0}^{L} \int_{t-\ell'}^t \frac{1}{\ell'^2}dt' d\ell'= \int_{\ell_0}^{L}\frac{1}{\ell'}d\ell' =
     \ln \frac{L}{\ell_0}
\end{equation}
As a consequence, the scaling property of the
random measure is obtained: 
$\mathbb{E}[  e^{qM(A_{\ell_0})} ] =e^{\Psi(q) m(A_{\ell_0})}=\left(\frac{L}{\ell_0}\right)^{\Psi(q)}$.
We may note also that for a rescaling factor $b< 1$, the control measure of the cone
$m(A_{\ell_0}(t))$ obeys the following scaling relation: $m(A_{b\ell_0}(bt))=-\ln b+m(A_{\ell_0}(t))$. From this,
the following relation is obtained for the ID stochastic process $\omega_{\ell_0}(t)=M(A_{\ell_0}(t))$:
\begin{equation}
    \omega_{b\ell_0}(bt) \overset{d}{=} \Omega_b + \omega_{\ell_0}(t)
\label{rescaling}
\end{equation}
where $\Omega_b$ is an ID random variable independent of $ \omega_{\ell_0}(t)$ and verifying $\mathbb{E}[  e^{q\Omega_b} ] =b^{-\Psi(q) }$. This relation will be used in the next sections.

Finally, the continuous multifractal process at scale $\ell_0$, $\epsilon_{\ell_0}$ is built by considering the normalization of the exponential of $\omega_{\ell_0}(t)$, the stochastic measure estimated over the cone:
\begin{equation}
    \epsilon_{\ell_0}(t)= \frac{e^{  M(A_{\ell_0}(t)) } }{\mathbb{E}[ e^{ M(A_{\ell_0}(t))}  ]}
\label{continuous}
\end{equation} 
The statistical moments of this quantity are scaling by construction, involving the log-ID moment function:
\begin{equation}
\mathbb{E}[\left(\epsilon_{ \ell_0}\right)^q ]=\left(\frac{L}{\ell_0}\right)^{K(q)}
\end{equation}
where $K(q)=\Psi(q)-q\Psi(1)$ verifies $K(1)=0$. For example for a lognormal process \replaced[id=YH]{it is given by:}{it writes:}
\begin{equation}
    K(q)=\frac{\mu}{2}\left(q^2-q\right)
\end{equation} 
where $\mu>0$ is an intermittency parameter: the larger this parameter, the more intermittent the stochastic process generated (see an example in Figs. 3 and 4). For a log-stable model \cite{Schertzer1987,Kida1991,Schmitt1992}, the expression is:
\begin{equation}
    K(q)=\frac{C_1}{\alpha-1}\left(q^{\alpha}-q\right)
\end{equation} 
where $0 <  \alpha \le 2$ is the Lévy-stable index (when $\alpha=2$, the lognormal model is recovered),
and $0< C_1 <1$ is another parameter, the codimension of the mean. 
Finally, another classical model in the turbulence literature is the log-Poisson model \cite{She1994,Dubrulle1994,She1995}, which \replaced[id=YH]{takes the}{writes in its} general form:
\begin{equation}
    K(q)=c \left[ (1-\beta)q-1+\beta^q \right]
\end{equation} 
where $c>0$ and $0< \beta<1$. For the She-L\'{e}v\^{e}que model the original parameters were $c=2$ and $\beta=2/3$ but
other choices are possible.

\begin{figure}[htbp]
\centerline{\includegraphics[width=0.75\linewidth,clip]{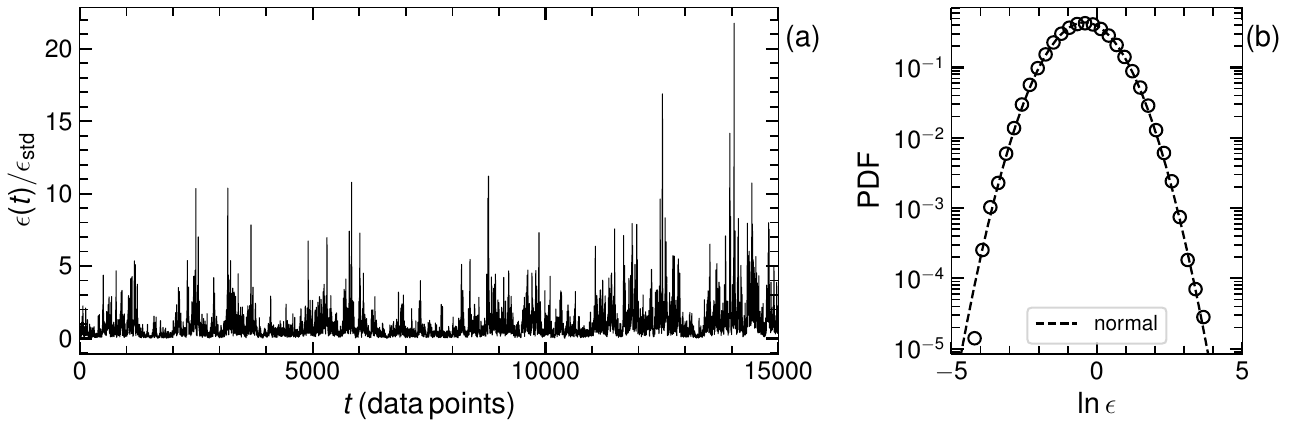}}
\caption{Examples of multifractal time series $\epsilon$ generated by the continuous multiplicative process with a scale ratio $2048$ and an intermittency parameter $\mu=0.1$: (a) the time series normalized by its standard deviation and (b) the test of the log-normal distribution.}
\label{fig:epsilon}
\end{figure}

\begin{figure}[htbp]
\centerline{\includegraphics[width=0.75\linewidth,clip]{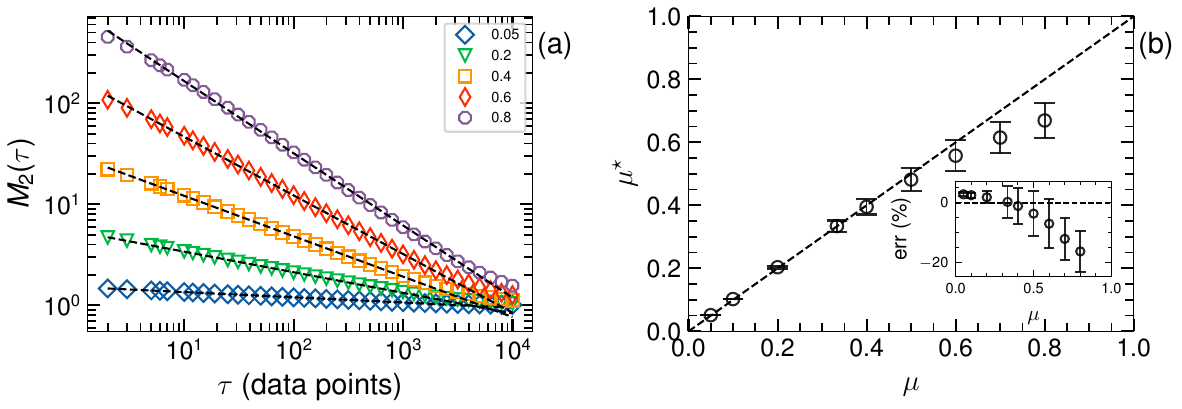}}
\caption{(a) Examples of the \replaced[id=YH]{second-order}{second order} moment of the coarse-grained multifractal time series $\epsilon$ with an intermittency parameter $\mu \in [0.05,0.8]$. The dashed line is the power-law fit on the range $1\leq \tau \leq 1000$ data \replaced[id=YH]{points}{point}; (b) The estimated $\mu^{\star}=K(2)$ versus the given $\mu$. The inset shows the relative error $(\mu^{\star}-\mu)/\mu\times 100\%$. The error bar is the standard deviation from 10,000 independent realizations of 262,144 data points each.  }
\label{fig:mu_est}
\end{figure}

\subsection{The multifractal random walk built using a multiplicative cascade}
The multifractal random walk (MRW) was first introduced as a discrete process \cite{Bacry2001}, before a continuous
version was introduced and studied \cite{Muzy2002}. It can be defined using a stochastic integration
of a cascade process:
\begin{equation}
X_{\ell_0}(t)=\int_0^t \epsilon_{\ell_0}(s)^{1/2} d W(s)
\label{MFR}
\end{equation}
The MRW is the limit $X(t)= \lim_{\ell_0 \to 0} X_{\ell_0}(t)$. Its scaling properties can be estimated
by considering the rescaling (for $b<1$):
\begin{align}
\begin{split}
X_{b \ell_0}(bt)
& = \int_0^{bt} \epsilon_{b\ell_0}(s)^{1/2}  d W(s) = \int_0^{t} \epsilon_{b\ell_0}(bs')^{1/2}  d W(bs') \\
&  \overset{d}{=} {b^{1/2}}\frac{e^{\Omega_b/2}} {\mathbb{E}[  e^{\Omega_b}]^{1/2} }\int_0^t \epsilon_{\ell_0}(s')^{1/2} d W(s') \overset{d}{=} e^{\frac{1}{2}\Omega_b} \left( b^{1+\Psi(1)}\right)^{1/2}   X_{\ell_0}(t)
\label{eq:scaling_MRW}
\end{split}
\end{align}
\comment[id=YH]{Renamed duplicate label eq:scaling to eq:scaling\_MRW.}
where Eq.\,\eqref{rescaling}  was used to introduce $\Omega_b$. By fixing $t=T$ and taking $t'=bt$, and considering the limit process $X(t)= \lim_{\ell_0 \to 0} X_{\ell_0}(t)$ we obtain the following rescaling expression:
\begin{equation}
     X(t') \overset{d}{=} e^{\frac{1}{2}\Omega_b} \left( b^{1+\Psi(1)}\right)^{1/2}   X(T)
\end{equation}
with $b=t'/T$. \replaced[id=YH]{Taking the $q$th-order statistical moment of both sides finally yields}{The statistical moment of order $q$ of both sides give finally} 
\begin{equation}
    \mathbb{E}[  \vert X(t') \vert^q ] = b^{-\Psi(q/2)+\frac{q}{2}\Psi(1)+q/2} \mathbb{E}[ \vert X(T) \vert^q ]
    = \left( \frac{t'}{T}\right)^{\frac{q}{2}-K(\frac{q}{2})} \mathbb{E}[ \vert X(T) \vert^q ]
\end{equation}
proving that the MRW has multiscaling properties with
\begin{equation}
    \zeta_{\mathrm{MRW}}(q)=\frac{q}{2}-K\left( \frac{q}{2}\right)
\end{equation}
where we used the fact that $T$ is fixed and \replaced[id=YH]{$\mathbb{E}[\vert X(T) \vert^q]$}{$\mathbb{E}[  X(T)^q ]$} is a constant. The MRW can be generated using any log-ID model. Its $H$ parameter is given by \replaced[id=YH]{$H_{\mathrm{MRW}}=\zeta_{\mathrm{MRW}}(1)=1/2-K(1/2)$}{$H_{MRW}=\zeta_{MRW}(1)=1/2-K(1/2)$}, which is usually slightly larger than 1/2 since $K(q)<0$ for $q \in (0,1)$. For example for a lognormal process, we obtain 
$H=1/2+\mu/8$, where $\mu$ is the intermittency parameter ($\mu=K(2)$). The MRW is thus
useful for processes for which $H$ is close to 1/2, such as finance \cite{Schmitt1999,Lux2001}, but cannot be used
for other processes for which $H$ is typically smaller than $1/2$, such as e.g. turbulence.
A similar process but with a free parameter $H \in (0,1)$ would give more freedom. This is the topic of
the next section.

\subsection{The multifractal Volterra process}

Combining the two previous constructions, we now introduce a class of stochastic processes that we call Multifractal Volterra Processes (MVPs).
\begin{equation}
V_{\ell_0}(t)=\int_0^t K_h(t,s) \left( \epsilon_{\ell_0}(s)\right)^{1/p} d W(s)  
\label{eq:MVP}
\end{equation}
where $p>0$ is a parameter and the notation $h \in (0,1)$ is used here, since the Hurst exponent $H$ can be different from $h$. 

\begin{proposition}
For a finite small-scale cutoff $\ell_0$, the Multifractal Volterra
Process defined by Eq.~(\ref{eq:MVP}) satisfies the joint multifractal scaling relation characterized by the exponents
\begin{equation}
\zeta_{\mathrm{MVP}}(q)=qh-K(q/p),
\label{result1}
\end{equation}
for the range of orders $q$ for which the corresponding moments exist.
\end{proposition}

\begin{corollary}
Since $K(1)=0$, the MVP satisfies
\begin{equation}
\zeta_{\mathrm{MVP}}(p)=ph.
\label{result2}
\end{equation}

\end{corollary}

\begin{proof}
The same rescaling procedure can be 
introduced as done above, by considering a rescaling (for $b<1$):
\begin{align}
\begin{split}
V_{b \ell_0}(bt)
& = \int_0^{bt} K_h(bt,s) \epsilon_{b\ell_0}(s)^{1/p}  d W(s) = \int_0^{t} K_h(bt,bs') \epsilon_{b\ell_0}(bs')^{1/p}  d W(bs') \\
&  \overset{d}{=} b^{h-1/2}b^{1/2}\frac{e^{\Omega_b/p}} {\mathbb{E}[  e^{\Omega_b}]^{1/p} }\int_0^t K_h(t,s')\epsilon_{\ell_0}(s')^{1/p} d W(s') \overset{d}{=} b^h e^{\frac{1}{p}\Omega_b} b^{\Psi(1)/p}   V_{\ell_0}(t)
\label{eq:scaling_MVP}
\end{split}
\end{align}
\comment[id=YH]{Renamed duplicate label eq:scaling to eq:scaling\_MVP.}
The kernel introduced a rescaling with exponent $h-1/2$, the 
Wiener integration a term with exponent $1/2$, while the multiplicative cascade term \replaced[id=YH]{$\epsilon_{\ell_0}(s)$}{$\epsilon_{\ell_0}(t)$}
introduces \replaced[id=YH]{factors}{a term} of the form $ e^{\frac{1}{p}\Omega_b}$ \added[id=YH]{and $b^{\Psi(1)/p}$}. This shows that
$\mathbb{E}[ \vert V_{b \ell_0}(bt)\vert^q ] =b^{qh+q\Psi(1)/p-\Psi(q/p)}\mathbb{E}[ \vert V_{ \ell_0}(t)\vert^q ]$, using the fact that $\mathbb{E}[ e^{\frac{q}{p}\Omega_b} ]=b^{-\Psi(q/p)}$.
From this, introducing the relation $q\Psi(1)/p-\Psi(q/p)=-K(q/p)$, we obtain finally:
\begin{equation}
    \mathbb{E}[ \vert V_{b \ell_0}(bt)\vert^q ] 
    = b^{qh-K(\frac{q}{p})} \mathbb{E}[ \vert V_{ \ell_0}(t)\vert^q ]
\label{eq:scaling3}
\end{equation}
Equation~(\ref{eq:scaling3}) expresses an exact joint scaling relation in which both 
the observation time and the small-scale cutoff are rescaled by the 
same factor $b$. This is the natural scaling transformation for a 
process defined at finite resolution: the dimensionless scale ratio 
$t/\ell_0$ is preserved under the transformation
$(t,\ell_0)\rightarrow(bt,b\ell_0)$. Consequently, for scales well 
separated from the cutoff, $\ell_0 \ll t \ll L$, Eq.~(\ref{eq:scaling3}) yields the 
multifractal scaling exponent $\zeta_{\mathrm{MVP}}(q)=qh-K(q/p)$ 
given in Eq.~(\ref{result1}), which is expected to be recovered from 
finite-resolution numerical realizations over their scaling range. 

The Hurst index of the process generated this way is:
\begin{equation}
    H=\zeta_{\mathrm{MVP}}(1)=h-K(1/p),
\end{equation} 
which for the usual case $p>1$ gives $H>h$. Since $K(1)=0$ one obtains Eq.~(\ref{result2}).
\end{proof}

This way, from the relation $\zeta(3)=1$, the Eulerian velocity field in turbulence can be simulated by considering 
$h=1/3$ and $p=3$, obtaining the expression called refined similarity hypothesis proposed by Kolmogorov \cite{Kolmogorov1962}: $\zeta(q)=q/3-K(q/3)$. Importantly, the exact relation $\zeta(3)=1$ is independent of the specific 
log-ID model used for the multiplicative cascade.
Similarly, the Lagrangian velocity field, as well as passive scalar field, \replaced[id=YH]{satisfy}{verify} $\zeta_L(2)=1$ showing that they can be modeled by considering $h=1/2$ (in this case there is no more kernel) and $p=2$.

In summary, the parameters introduced in the construction of the model provide flexibility in the class of processes that can be simulated. The parameter $h$ characterizes the degree of non-stationarity and is closely related to the Hurst exponent. The parameter $p$ corresponds to the exponent arising from dimensional analysis in turbulence (with $p=3$ for velocity turbulence) and provides a supplementary degree of freedom in the parameter space. For the simple choice $p=1$, the parameter $h$ is directly the Hurst exponent: \replaced[id=YH]{$H=\zeta_{\mathrm{MVP}}(1)=h$}{$H=\zeta_{MVP}(1)=h$}. Finally, the function $K(q)$ takes an analytical form determined by the specific log-ID model considered.

\section{Relations with previous models}\label{sec:comparison}
Multiplicative cascade models have been used since the 1950s in geology \cite{Dewijs1951} and since the 1960s in turbulence \cite{Yaglom1966,Mandelbrot1974}. Such models generate singular measures, for instance the energy dissipation field in fully developed turbulence. To model the velocity field, or more generally a non-stationary one-dimensional random field with stationary increments—sometimes referred to as multiaffine—discrete constructions were proposed in the 1990s \cite{Vicsek1991,Benzi1993}. \replaced[id=YH]{Several specific models were subsequently proposed, as discussed below.}{Later several specific models were proposed, discussed in the sections below.}

\subsection{Multifractal time and Multifractal Model of Asset Return}
In the late 1990s, Mandelbrot and collaborators introduced a continuous model, using fBm with multifractal time, also known as the Multifractal Model of Asset Returns (MMAR) \cite{Mandelbrot1997}. In this model, originally developed for financial time series, \replaced[id=YH]{an}{a} fBm is subordinated to a multifractal time process defined as the integral of a multiplicative cascade measure. This construction generates nonlinear scaling exponents 
$\zeta(q)=qH-K(qH)$ characteristic of multifractal processes.
However, this model relies on a stochastic time change and therefore does not provide a direct stochastic representation of the cascade acting on the increments themselves. 

\subsection{Multifractal random walk and constructions based on stochastic integration with respect to fBm }
Shortly thereafter, the multifractal random walk (MRW) model was introduced, first in a discrete formulation \cite{Bacry2001} and later in a continuous one \cite{Muzy2002,Bacry2003}. This model produces a specific form of the scaling function $\zeta(q)$ which restricts the range of parameters that can be explored, in particular with respect to the Hurst exponent. In its original formulation, the model relies on a Wiener integral. 

Related constructions based on stochastic integration with respect to fractional Brownian motion were later proposed, but only under the constraint $H>1/2$ \cite{Ludena2008,Ludena2009,Abry2009}. Extensions to the case $H<1/2$ have also been suggested \cite{Perpete2013,Schmitt2015}; however, they still do not allow the full range of parameters to be explored. This limitation is particularly relevant for turbulence applications, where values $H<1/2$ are of special interest.
The model proposed here relies on a stochastic integral with respect to a Wiener process, combined with a kernel ensuring scale invariance with exponent $h$, in contrast to constructions based on fractional Brownian noise. This formulation allows the kernel exponent $h$ to span the full interval $(0,1)$, including  $h<1/2$.
It is important to stress that this construction is not equivalent 
to a stochastic integration with respect to \replaced[id=YH]{an fBm}{fBm}. 
In general,
\begin{equation}
\int_0^t f(s)\,dB_h(s)
\neq
\int_0^t K_h(t,s)f(s)\,dW(s).
\end{equation}
In the MVP construction, the multiplicative cascade acts directly on 
the Wiener integrand, while the fractional scaling is introduced 
independently through the deterministic Volterra kernel. This separation 
constitutes the main difference between the present model and previously 
proposed multifractal fractional random walks.

\subsection{Non-zero skewness and leverage effect}
Our focus here is on constructing a model that reproduces the desired statistical properties characterized by the scaling exponents $\zeta(q)$. We do not attempt to incorporate additional mechanisms that would generate non-zero skewness. Such extensions have been proposed both in finance and in turbulence. In finance, they are used to account for the leverage effect \cite{Bouchaud2001}, whereby past increments are negatively correlated with the squared future increments. 
The construction is based on stochastic integration with respect to fractional Brownian noise with $H>1/2$, where the random measure (the $\epsilon$ term generated by the cascade) is correlated with the underlying noise \cite{Bacry2012,Fauth2014}. 
More recently, a continuous model based on a construction using a continuous wavelet basis has been proposed \cite{Muzy2019}. This framework makes it possible to reproduce both the leverage effect and a scaling law of the form $\zeta(q)=qH-K(q)$, with the weak constraint $H> \mu/2$, where $\mu$ denotes the intermittency parameter.  The model therefore allows for a broader range of admissible values of $H$. In turbulence, a similar mechanism has been introduced to reproduce Kolmogorov\replaced[id=YH]{'}{’}s 4/5 law for the velocity field. The model is developed through a step-by-step construction, resulting in a formulation where the kernel is correlated with the noise driving the stochastic integration \cite{Chevillard2019}.
These models, which generate non-zero skewness, also exhibit time-reversal asymmetry, a feature often associated with irreversibility. It is worth noting that our model, being causal by construction, also displays time-reversal asymmetry.

\section{Numerical Illustrations}\label{sec:illustration}
In this section numerical simulations are performed as illustrations of the properties of the series generated through this expression.

\subsection{Numerical implementation}

The numerical implementation of MVP is performed at a finite resolution $\ell_0$. We consider a
regular time grid $t_i=i \ell_0$, and a
large integral scale $L$, defining the scale ratio
$\lambda=L/\ell_0$. The log-ID multiplicative
process $\epsilon_{\ell_0}(t_i)$ is first generated using the causal
cone construction introduced in Sec.~\ref{sec:theory}. In the following, we consider lognormal
cascades, although the same procedure can be applied to other
log-ID models such as the log-Poisson and log-stable models.

Once the multiplicative process has been generated, the stochastic
integral defining the MVP is evaluated numerically on the same discrete grid. Introducing
independent Gaussian random variables $\xi_j$ with zero mean and
unit variance, the Wiener increments are written as
$\Delta W_j=\sqrt{\ell_0}\,\xi_j$. The discretized process is then
approximated by
\begin{equation}
 V_i =
 \sum_{j=0}^{i-1}
 K_h(t_i,t_j)\,
 \epsilon_{\ell_0}(t_j)^{1/p}\,
 \Delta W_j .
 \label{eq:MVP_discrete}
\end{equation}
This expression provides a direct numerical implementation of the
MVP from two independent stochastic ingredients: the log-ID
multiplicative cascade and the Gaussian Wiener increments. The
Volterra kernel $K_h$ introduces the prescribed fractional scaling,
whereas the multiplicative term introduces intermittency.

The numerical experiment comprises 4{,}000 realizations, each with 10{,}000 data points. The realizations are then partitioned randomly into 40 groups of 100.
The scaling properties of the simulated series are estimated from the structure functions in a log--log representation, using moment orders $q$ from $-0.25$ to $6$.\comment[id=YH]{Sec. I defines structure functions for $q>0$, whereas here negative orders down to $q=-0.25$ are also evaluated.} The uncertainty on $\zeta(q)$ is quantified as the standard deviation across the 40 group-wise estimates on the range $10\leq \tau \leq 2,000$ data points.
The exponents obtained from the numerical simulations can be directly compared with the theoretical prediction\deleted[id=YH]{.}
$\zeta(q)=qh-K(q/p)$ derived above.

\subsection{Turbulent multifractal Volterra process}

\begin{figure}[htbp]
\centerline{\includegraphics[width=0.65\linewidth,clip]{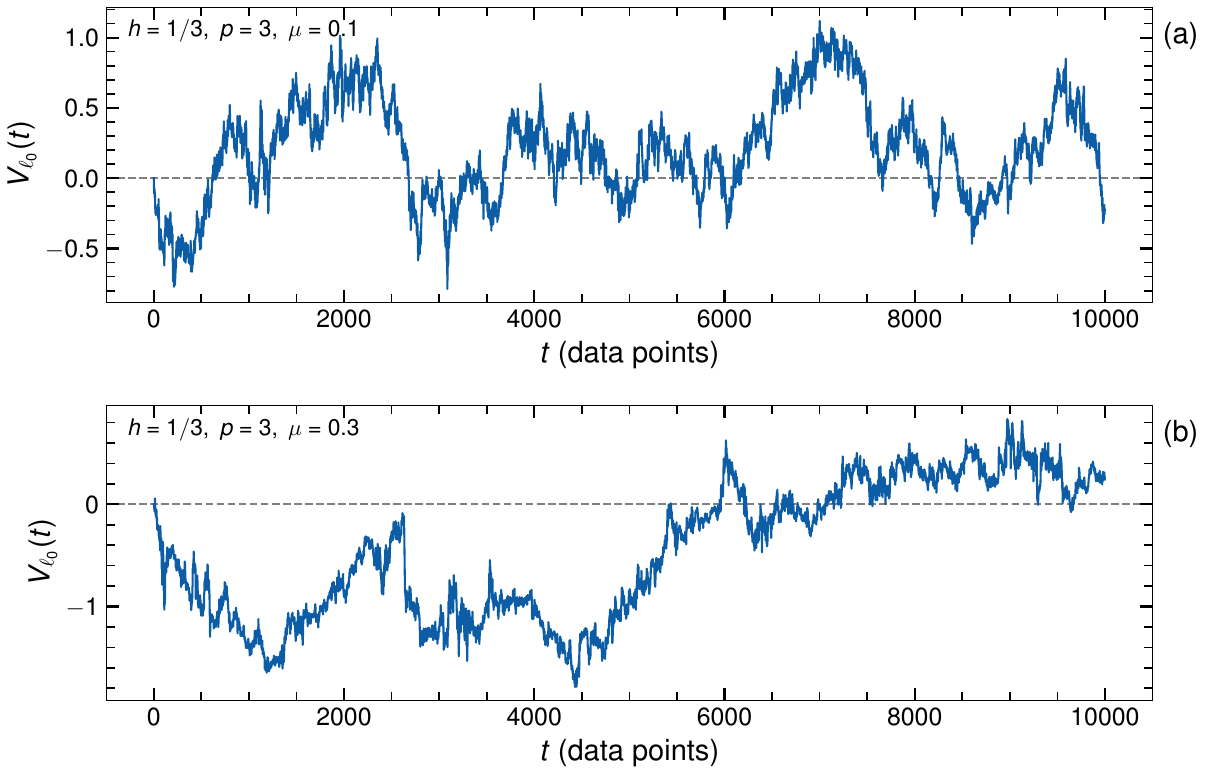}}
\caption{Examples of multifractal \replaced[id=YH]{Volterra process}{Volterra-L\'{e}vy}  $V_{\ell_0}(t)$ generated by the continuous multiplicative process with a scale ratio $2048$, Hurst number  $h=1/3$, $p=3$ and  intermittency parameter (a) $\mu=0.1$ and (b) $\mu=0.3$. }
\label{fig:VMLTurbulence}
\end{figure}

\begin{figure}[htbp]
\centerline{\includegraphics[width=0.8\linewidth,clip]{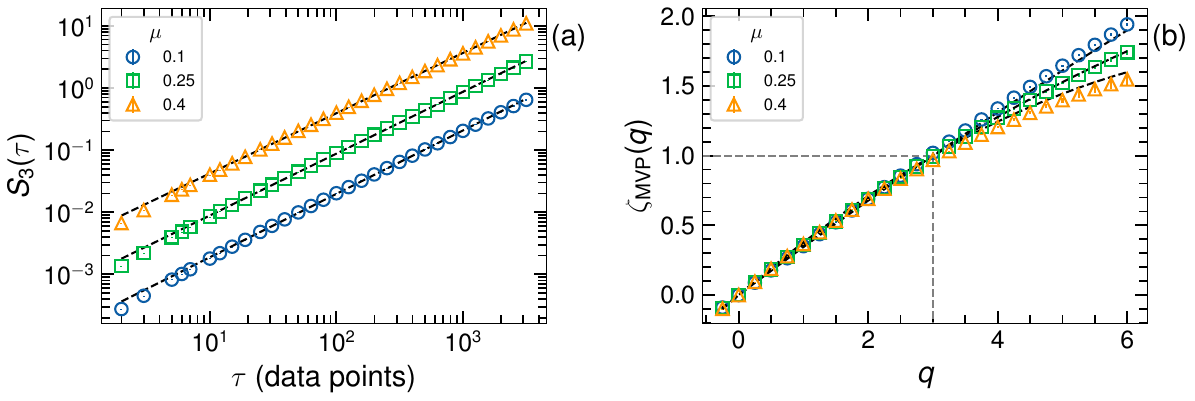}}
\caption{(a) The experimental third-order structure function $S_3(\tau)$ estimated from the multifractal  \replaced[id=YH]{Volterra process}{Volterra-L\'{e}vy}  $V_{\ell_0}(t)$ with a given \replaced[id=YH]{Hurst}{hurst} number $h=1/3$, $p=3$ and intermittency parameter \replaced[id=YH]{$\mu\in \{0.1, 0.25, 0.4\}$}{$\mu\in [0.1, 0.25, 0.4]$} to mimic the hydrodynamic turbulence. The dashed line is the power-law fit on the range $10\leq \tau \leq 2,000$ data points. (b) The corresponding estimated  \replaced[id=YH]{$\zeta_{\mathrm{MVP}}(q)$}{$\zeta_{MVP}(q)$}. The dashed line is the theoretical values from Eq.\eqref{result1}. }
\label{fig:TurbulenceZeta}
\end{figure}

Here we choose the following parameters: $h=1/3$, $p=3$, and a lognormal cascade with intermittency parameter $\mu \in \{0.1, 0.25, 0.4\}$ to mimic hydrodynamic turbulence with (approximately) lognormal intermittency. Figure~\ref{fig:VMLTurbulence} shows the synthesized time series for a scale ratio $2048$ and length $10{,}000$ data points (for each value of $\mu$). The scaling regime of the structure function is therefore expected over $10\leq \tau \leq 2{,}000$, see Fig.~\ref{fig:TurbulenceZeta}(a), where the dashed line indicates the corresponding power-law fit. The measured scaling exponents \replaced[id=YH]{$\zeta_{\mathrm{MVP}}(q)$}{$\zeta_{MVP}(q)$} are shown in Fig.~\ref{fig:TurbulenceZeta}(b), together with the theoretical prediction (dashed line). Overall, the agreement is good;
Since typical values reported for hydrodynamic turbulence are in the range $0.2\leq \mu \leq 0.3$ \cite{Sreenivasan1993}, these simulations indicate that the model can reproduce the observed multiscaling in that regime\replaced[id=YH]{.}{..}


\section{Conclusion}\label{sec:conclusion}
Here, a new expression for the construction of a non-stationary multifractal process is proposed based on a Volterra integral involving a kernel and a multiplicative process. The new model, called the Multifractal Volterra process, is a mixture of \replaced[id=YH]{an}{a} fBm representation and \replaced[id=YH]{an}{a} MRW construction. It was shown analytically to generate the desired multiscaling properties, and some simulations for given parameters were produced. 
This can be used in turbulence, in natural sciences such as hydrology, ocean or atmospheric sciences, in astrophysics, in finance, in engineering. The proposed formula can generate a non-stationary process with the desired scaling range and for \replaced[id=YH]{arbitrarily}{arbitrary} long time series. Since multifractal and scaling processes are ubiquitous in natural and fundamental sciences, such an algorithm can find applications in many different contexts.

\begin{acknowledgments}
An invited professor position funded by Universit\'e du Littoral C\^{o}te d'Opale (ULCO) and the University of Lille  supported the stays of \replaced[id=YH]{YH}{Y. H.} in France, contributing to this collaboration.  YH  was supported in part by the National Natural Science Foundation of China (Grant Nos.~U22A20579, 42650123 and 42650297).
The authors acknowledge the use of Gemini to help debug and optimize the Python/Rust scripts used for the numerical simulations in Section~\ref{sec:illustration}. All AI-generated code and numerical outputs were independently validated by the authors against analytical benchmarks, and the authors take full responsibility for the results. The source code will be made publicly available upon acceptance of the manuscript.

\end{acknowledgments}

\bibliography{MFsimulation}

\end{document}